\documentclass[12pt]{article}
\usepackage{amsmath,amssymb,graphicx,booktabs,xcolor,cite}
\graphicspath{{figures/}}
\renewcommand{\Re}{{\rm Re}}\renewcommand{\Im}{{\rm Im}}

\newcommand{\beq}{\begin{eqnarray}} 
\newcommand{\eeq}{\end{eqnarray}}

\begin{document}

\begin{flushright}
{\tt KCL-PH-TH/2026-34, CERN-TH-2026-325}
\end{flushright} 

\vspace*{5mm} 

\begin{center}

\mbox{\large\bf  Interference effects in MSSM Higgs boson searches at high $\tan \beta$:}

\vspace*{2mm}

\mbox{\large\bf  the $\mathbf{gg \to b\bar b H/A \to 4b}$ and $\mathbf{gg \to tbH^\pm\to 2t2b}$ channels}

\vspace*{8mm}

{\sc Abdelhak~Djouadi$^{1                 }$} and  {\sc John Ellis$^{2,3}$} 

\vspace{6mm}

{\small 
\mbox{ \hspace*{-6mm} $^1$ Departamento de F\'isica Te\'orica y del Cosmos, Universidad de Granada,
18071 Granada, Spain.} \\[2mm] 

$^2$ Theoretical Physics Department, CERN, CH 1211 Geneva, Switzerland.\\[2mm]

$^3$ Physics Department, King’s College London, Strand, London, WC2R 2LS, United Kingdom.
}

\end{center}

\vspace*{8mm}

\begin{abstract}
\noindent
At large values of the parameter $\tan\beta$, the heavy neutral Higgs bosons $H,A$ of the minimal supersymmetric Standard Model (MSSM) are produced in association with $b$ quarks and decay predominantly into $b\bar b$ pairs, while the charged $H^\pm$ bosons are produced in association with $\bar t b$ and decay into $t \bar b$ pairs. Numerous LHC searches have been performed in these two channels but they have been interpreted in the narrow-width approximation, neglecting interference with the Standard Model backgrounds. We  identify the channels in which interference matters, using as criterion the complex Fano parameter $\hat\kappa$, the ratio of the resonant to the non-resonant amplitude at the peak. We calculate interference effects in the $gg \to b\bar bH/A\to b\bar bb\bar b$ and $gg \to tbH^\pm\to t\bar tb\bar b$ channels using exact tree-level matrix elements. In the $b\bar bb\bar b$ channel, the interference with QCD four-$b$ production proceeds through diagrams in which the resonant $b$ and $\bar b$ belong to different QCD quark lines. We find $\hat\kappa\approx -10$ almost independently of $M_A$ and $\tan\beta$, the two basic inputs of the MSSM, a peak--dip distortion of about $\pm10\%$ of the signal, a downward shift of the apparent mass by about $1\%$, and a net change of the fitted signal of $0$ to $+10\%$. In the $t\bar tb\bar b$ channel, the resonant interference {with the QCD background is small}, since $|\hat\kappa|\simeq25$--$40$, but a broad non-resonant destructive interference reduces the fitted signal by up to 10\%. The corresponding shifts of the exclusion contours in the searches made by the ATLAS and CMS collaborations are of order one to two units in $\tan\beta$, in regions that are presently also excluded by other searches  that  have negligible interference effects.
\end{abstract}

\newpage

\section{Introduction}\vspace*{-2mm}
\label{sec:intro}

{One of the most active experimental searches pursued at the LHC  by the ATLAS and CMS collaborations concerns the particle spectrum of supersymmetric theories \cite{Drees:2004jm} and, in particular, its Higgs sector. The minimal supersymmetric extension of the Standard Model, the MSSM, contains two complex scalar doublet fields that,  after electroweak symmetry breaking, lead to five physical states \cite{Djouadi:2005gj}: two CP-even neutral states $h$ and $H$, the former being identified with the observed 125 GeV Higgs boson \cite{Observed}, a CP-odd neutral state $A$ and a pair of charged bosons $H^\pm$.  Once the radiative corrections, which play a critical role in the MSSM Higgs sector \cite{Slavich:2020zjv}, are absorbed into the measured value of $M_h$, the sector is characterised by the pseudoscalar Higgs mass $M_A$ and $\tan\beta$, the ratio of the vacuum expectation values of the two initial doublet fields. This is the hMSSM~\cite{Djouadi:2013vqa}, often used by the LHC experiments to present their constraints~\cite{ATLPUB2024008,CMS:PhysRep2025}.}

{At large $\tan\beta$ values, the couplings of the $H$ and $A$ bosons, as well as those of the $H^\pm$ bosons, to bottom quarks and $\tau$ leptons are enhanced by $\tan\beta$, while those to top quarks and gauge bosons are suppressed, $\propto \cot \beta$. The heavy neutral states are then produced mainly in association with bottom quarks and in gluon fusion through $b$-quark loops, and they decay into $b\bar b$ (about $90\%$) and $\tau^+\tau^-$ (about $10\%$). The charged Higgs bosons are produced in association with top and bottom quarks and decay into $tb$ and 
$\tau\nu$, with the same rates. The resulting searches performed at the LHC~\cite{ATLAS:tautau,ATLAS:taunu,ATLAS:bbH,ATLAS:Hptb,CMS:bb2025} exclude most of the high-$\tan\beta$ region up to a mass of order $1$--$2$~TeV~\cite{ATLPUB2024008} ($H,A$ and $H^\pm$ are degenerate in mass in this -decoupling- regime).
All these searches have been interpreted in the narrow-width approximation, neglecting interference between the resonant Higgs signal and the QCD background, which can in general be extremely large.}  

In an earlier paper, we have discussed interference effects on MSSM Higgs searches in the low-$\tan\beta$ region, considering the processes $gg \to H \to WW,ZZ$ and $hh$ for the heavy CP-even Higgs bosons and $gg\to A \to hZ$ for the CP-odd Higgs~\cite{companion}.  
These processes interfere with the QCD background in which the various final states are generated in gluon-fusion via box diagrams involving virtual heavy quarks, mainly the top quark which has enhanced couplings to the Higgs bosons.   We have shown that the relevant criterion for the validity of the narrow width approximation is not the width-to-mass ratio $\Gamma/M$ but the complex Fano parameter $\hat\kappa$~\cite{Fano:1961zz}, the ratio of the resonant to the non-resonant amplitude at the peak. Interference becomes important when $|\hat\kappa|$ is of order a few, which can happen for resonances with $\Gamma/M\approx1\%$ when the couplings to the final state are small. 

In this paper we apply a similar analysis to the high-$\tan\beta$ region which, to our knowledge, has never been discussed. We first identify in Section~\ref{sec:survey} the channels in which such an interference can be relevant and briefly describe how it can be handled, and then evaluate its effect for the two channels that require its inclusion at high $\tan\beta$, $b\bar bH/A\to b\bar bb\bar b$ in Section~\ref{sec:bbH} and $tbH^\pm\to t\bar tb\bar b$ in Section~\ref{sec:Hp}.
These effects turn out to be small compared with the systematic uncertainties of the present experimental analyses using up to $140$~fb$^{-1}$ of luminosity, which have signal to background ratios of a few per cent. 

However, the interference effects we calculate here should be taken into account in future searches for $H/A$ and $H^\pm$ bosons using data from Run 3 of the LHC and from the HL-LHC, which should have smaller systematic uncertainties as well as much higher statistics. Additionally, the mass shift in the $b\bar b$ channel and the broad
interference in the $tb$ channel should be taken into account when the searches
become precise enough to measure the mass of any resonance signal.

\section{Interference Effects at high $\tan\beta$ in the MSSM}
\label{sec:survey}

A resonance interferes with a background only if the latter has the same initial state, the same colour state, and the same spin and CP quantum numbers as the final state. The size of the effect is set by the Fano parameter $\hat\kappa$~\cite{Fano:1961zz}. Near the peak, one may write the full amplitude $\mathcal A$ as a pole term with residue $\mathcal N$ plus a smooth non-resonant part $\mathcal R$ in the interfering partial wave:
\begin{equation}
\frac{|\mathcal A|^2}{|\mathcal R|^2}=\left|1+\frac{\hat\kappa}{\epsilon+i}\right|^2,\quad
\epsilon=\frac{m^2-M^2}{M\Gamma},\quad {\rm where} \quad
\hat\kappa \equiv\frac{\mathcal N}{M\Gamma\,\mathcal R(M^2)},
\label{eq:fano}
\end{equation}
which is the Fano profile~\cite{Fano:1961zz}. The pure resonance has height $|\hat\kappa|^2$ relative to the background. The interference distorts the line shape by an amount of relative size $1/|\hat\kappa|$: $\Re\,\hat\kappa$ produces an antisymmetric peak--dip structure, while $\Im\,\hat\kappa$ changes the rate by $2\,\Im\,\hat\kappa/|\hat\kappa|^2$ relative to the signal. With a detector resolution $\sigma_m$ larger than the width, the change of the signal yield extracted in a narrow-width analysis is approximately~\cite{companion}
\begin{equation}
\delta\simeq\frac{2\,\Im\,\hat\kappa+ c \, (\sigma_m/m)\,p\,\Re\,\hat\kappa}{|\hat\kappa|^2}\quad {\rm where} \quad c=4/\sqrt\pi \, ,
\label{eq:delta}
\end{equation}
and $p\approx-4$ to $-6$ is the logarithmic slope of the falling non-resonant spectrum. The antisymmetric part also shifts the apparent mass of the resonance, as for the diphoton mass of the $125$~GeV Higgs boson~\cite{Martin:2012xc}.

We apply these criteria to the Higgs channels that were searched for by the ATLAS and CMS collaborations in the various runs of the LHC,  in particular the search summary of ATLAS, which combines all channels ~\cite{ATLPUB2024008}, and ignoring those that have been discussed in our earlier paper \cite{companion}, namely $gg \to H\to WW,ZZ,hh$ and $gg\to A \to hZ$, which are relevant at low values of $\tan\beta$, we make the  classification shown in Table~\ref{tab:survey}.

\begin{table}[!h]
\centering\small
\begin{tabular}{lll}
\toprule
Channel & Interfering continuum &  Importance\\
\midrule
$gg/b\bar b\to H/A\to\tau\tau$ & Drell--Yan $Z/\gamma^*\to\tau\tau$ & negligible (initial state, helicity)\\
$tbH^\pm,\ H^\pm\to\tau\nu$ & $W\to\tau\nu$ & negligible ($\tau$ helicity)\\
$H$--$A$ interference & -- & vanishes for CP conservation\\
$t\bar tH/A\to t\bar tt\bar t$ & SM four-top production & small (colour)\\
$gg\to H/A\to t\bar t$ (low $\tan\beta$) & tree-level $gg\to t\bar t$ & large; included in the search\\
\midrule
$b\bar bH/A\to b\bar b$ & QCD $b\bar bb\bar b$ & discussed here\\
$tbH^\pm,\ H^\pm\to tb$ & QCD $t\bar tb\bar b$ & discussed here\\
\bottomrule
\end{tabular}
\caption{Channels of the ATLAS hMSSM summary at high $\tan\beta$~\cite{ATLPUB2024008} (and, for comparison, the $t\bar t$ channels) and their potential for signal--background interference.}
\label{tab:survey}
\end{table}

The particularities of the relevant channels are as follows (note that the nearly degenerate $H$ and $A$ states do not interfere in CP-even observables when CP is conserved; their interference is relevant only in CP-violating scenarios~\cite{Fuchs:2014ola}). 

--  The $gg \to H/A\to\tau\tau$ channel drives most of the exclusion at high $\tan\beta$, and is immune to interference effects. In gluon fusion the Drell--Yan background is $q\bar q$-initiated, so there is nothing to interfere with. In $b\bar b$ annihilation, $b\bar b\to Z/\gamma^*\to\tau\tau$ has the same initial state, but a scalar produces a $\tau$ pair with identical   helicities while a vector produces opposite helicities, so the overlap is suppressed by $m_\tau/M$. 

-- Similarly, $H^\pm$ and $W^\pm$ produce $\tau$ leptons with opposite polarisations, a property that the searches use as a discriminant. The widths, a few per cent of the mass at $\tan\beta\approx50$, are also much smaller than the $\tau\tau$ mass resolution.

--                In the $gg\to H/A\to t\bar t$ channel that is relevant at low $\tan\beta$, the continuum is tree-level QCD, $|\hat\kappa|$ is of order one and interference is an important effect~\cite{Dicus:1994bm,DEQ:2024}; it is included in the ATLAS search~\cite{ATLAS:2024tt}. Near the $t\bar t$ threshold there is also interference with toponium production~\cite{DEQ:2024}. In $t\bar tH/A\to t\bar tt\bar t$ the resonant $t\bar t$ pair is a colour singlet, while the SM four-top background produces the pairs mainly as colour octets, so the interference is small.

-- Two channels remain. In $b\bar bH/A\to b\bar bb\bar b$, the four-bottom final state is shared with the overwhelming QCD background, and the width grows like $\tan^2\beta$, reaching a few per cent of the mass. In $tbH^\pm\to t\bar tb\bar b$, the final state is shared with QCD $t\bar tb\bar b$ production, and the $H^\pm tb$ coupling, proportional to $m_t$ or $m_b\tan\beta$, gives no helicity suppression. In both cases the only obvious suppression is from colour, so $|\hat\kappa|$ need not be large. A dedicated analysis is therefore required, which we describe below. 


 As in the experimental analyses~\cite{ATLPUB2024008,CMS:PhysRep2025}, we use the hMSSM~\cite{Djouadi:2013vqa} in which the radiative corrections are traded for the measured $M_h$ value so that the CP-even $H$ mass and the mixing angle $\alpha$ are simply given by the $(\tan\beta, M_A)$ couple, while  $M_{H^\pm}^2=M_A^2+M_W^2$. The $H,A\to b\bar b$ widths are calculated following {\tt HDECAY} \cite{HDECAY} with, in the dominant $b\bar b$ channel,  the running $b$-quark mass $\overline m_b(M)\simeq 2.6$~GeV and including the QCD corrections;  the $\tau\tau$ and the subleading  $t\bar t$ (with NLO QCD corrections) channels are also included. For $H^\pm$, we include the decay $H^+\to t\bar b$ with both chiral couplings $\propto \overline m_t\cot\beta $ and $\overline m_b\tan\beta$ with running masses and the QCD corrections, as well as the channels $H^+\to\tau^+\nu$ and $H^+\to W^+h$. The $\Delta_b$ corrections to the $b$-quark Yukawa coupling \cite{Deltab} are not included in the hMSSM. As shown below, the interference parameter is nearly independent of them.

\begin{figure}[!h]
\centering
\includegraphics[width=0.8\textwidth]{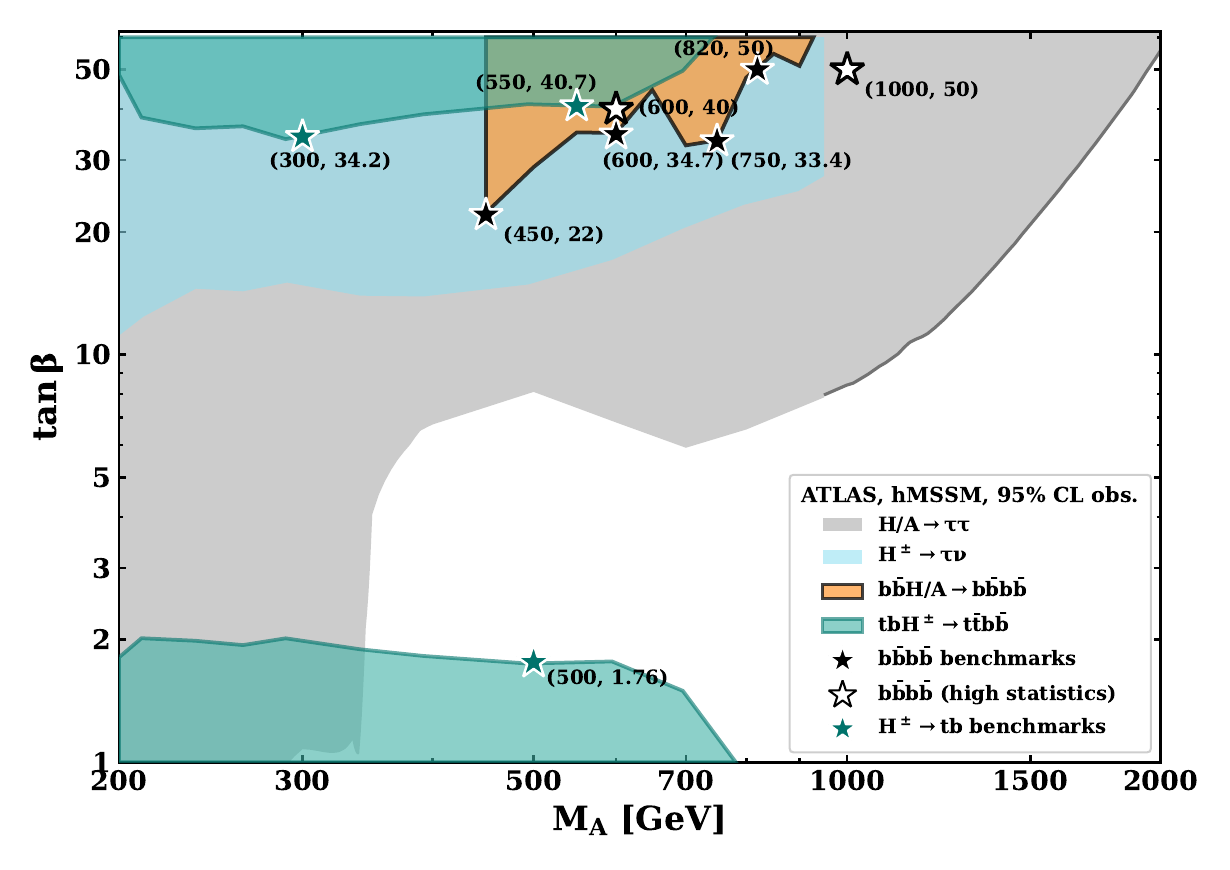}
\vspace*{-3mm}
\caption{Regions of the hMSSM $[M_A, \tan\beta]$ plane excluded at 95\%CL by the ATLAS searches for $b\bar b H/A \to  b\bar b b \bar b$, $tb H^\pm \to t\bar t b \bar b$, $H/A \to \tau\tau$ and $H^\pm \to  \tau \nu$  \cite{ATLPUB2024008}. The black and teal stars are our benchmark points, chosen on the observed boundaries of the $4b$ and $tb$ channels, respectively; the open stars are the two higher-statistics $4b$ points of Table 2, which lie inside the excluded region.}
\label{fig:bench}
\vspace*{-3mm}
\end{figure}

 We choose benchmark points on the observed boundaries of the ATLAS 2024 summary~\cite{ATLPUB2024008}, which we extracted from its Fig.~1(a) using the colours of the contours;  the result is shown in Fig.~\ref{fig:bench}. For $b\bar bH/A\to b\bar b$ we take $(M_A,\tan\beta)=(450,22)$, $(600,34.7)$, $(750,33.4)$ and $(820,50)$, with $\Gamma/M=0.9$, $2.2$, $2.0$ and $4.5\%$. For $H^\pm\to tb$ we take two points on the high-$\tan\beta$ boundary, $(M_A,\tan\beta)=(300,34.2)$ and $(550,40.7)$, i.e., $M_{H^\pm}=311$ and $556$~GeV with $\Gamma/M=1.1$ and $2.5\%$ and, for comparison, one on the low-$\tan\beta$ boundary, $(500,1.76)$, i.e., $M_{H^\pm}=506$~GeV with $\Gamma/M=1.4\%$.

 We have calculated the cross sections for the processes $pp\to b\bar bb\bar b$ and $pp\to t\bar tb\bar b$ at leading order in the four-flavour scheme, with $gg$ and $q\bar q$ initial states, using exact tree-level matrix elements from MadGraph5\_aMC@NLO~\cite{Alwall:2014hca}. All diagrams are included, with massive $b$ and $t$ quarks and, for $b\bar bb\bar b$, the diagrams related by the exchange of identical quarks; $Z, \gamma, W$ and $h$ exchanges are removed. Using the squared-coupling-order selection of the program, we obtain separately the signal $|\mathcal A_\phi|^2$, the interference $2\Re(\mathcal A_\phi\mathcal A^*_{\rm QCD})$ and the background $|\mathcal A_{\rm QCD}|^2$.

The heavy CP-even $H$ state is modelled by the SM Higgs field with its mass, width and Yukawa coupling reset. The CP-odd $A$ state is modelled with the hermitian pseudoscalar coupling $-(y_b/v)\,\phi\,\bar b\,i\gamma_5b$. We found identical signal and interference distributions for $H$ and $A$, within statistical errors, and the two do not interfere with each other.

In the case of $H^\pm$, we promoted the charged Goldstone boson of the SM to a physical scalar with its own mass and width; its couplings to $tb$ then have exactly the structure above, with the Yukawa parameters set to $\overline m_t\cot\beta$ and $\overline m_b\tan\beta$.

 The phase space is integrated with a dedicated multichannel Monte Carlo, with Breit--Wigner channels for each possible resonant pairing and logarithmic sampling of the spectator pair. It reproduces the exact four-body phase-space volume to within $1\%$. We use NNPDF2.3 LO parton densities~\cite{Ball:2012cx}, LO $\alpha_s$ and the reference scales $\mu_R\!=\!\mu_F\!=\! \frac12 H_T$, which we vary by factors of 2.

In the {$b\bar bb\bar b$ channel, } we require four $b$ quarks with $p_T>30$~GeV, $|\eta|<2.5$ and $\Delta R>0.4$; a looser selection with at least three such $b$ quarks is also studied. The resonance candidate is formed from the two leading $b$ quarks, with $p_T>0.25M$ and $0.15M$, and its mass $m_{12}$ in $[0.5M,1.5M]$.
For the {$t\bar tb\bar b$} final state,  we require both $b$ quarks to have $p_T>30$~GeV, $|\eta|<2.5$ and $\Delta R>0.4$, and the top quarks to satisfy $|\eta|<2.5$. The resonance candidates are $m(t\bar b)$ and $m(\bar tb)$, both of which enter the distributions.

Detector effects are modeled by Gaussian smearing with relative resolutions of $8$--$15\%$ (in the $b\bar b$ case) and $10$--$20\%$ (for $tb$). The change $\delta$ of the signal yield is obtained by fitting a Gaussian narrow-width template to the smeared signal with and without interference, at fixed background.

As for the extraction of $\hat\kappa$, we see in Eq.~(\ref{eq:fano}) that the ratio of interference to signal is linear in $\epsilon$:
\begin{equation}
{I}/{S}(\epsilon)=2\big[\epsilon\,\Re (1/\hat\kappa)-\Im (1/\hat\kappa) \big],
\label{eq:fit}
\end{equation}
so a linear fit to the parton-level $I/S$ ratio for $|\epsilon|<2.5$ determines $\hat\kappa$ directly, without any assumption about the structure of the non-resonant amplitude.

\section{Interference in the $b\bar bH/A\to b\bar bb\bar b$ channel}
\label{sec:bbH}

 A scalar or pseudoscalar produces the $b\bar b$ pair with equal helicities and in a colour singlet, whereas in QCD a $b$ and $\bar b$ on the same quark line have opposite helicities and form mostly a colour octet. With four identical-flavour quarks, however, there are QCD diagrams in which the resonant $b$ and $\bar b$ belong to \emph{different} quark lines. These diagrams avoid the helicity mismatch and have a colour-singlet component, suppressed only by $1/N_c$. The interference is therefore not width-suppressed as in the SM process $gg\to hh\to b\bar bb\bar b$, where $\Gamma_h/M_h\approx3\times10^{-5}$.


At large $\tan\beta$ both the resonant residue $\mathcal N$ (the product of production and decay vertices) and the width (dominated by $b\bar b$) are proportional to the square of the enhanced Yukawa coupling $y_b\propto\overline m_b\tan\beta$. They therefore cancel in $\hat\kappa$, Eq.~(\ref{eq:fano}). As a result $\hat\kappa$ is essentially independent of $\tan\beta$ and of the $\Delta_b$ corrections, which rescale $y_b$, and depends only weakly on the mass through the shape of the QCD amplitude. The results are thus not specific to the hMSSM.

\begin{table}[t]
\centering\footnotesize\setlength{\tabcolsep}{4pt}
\begin{tabular}{rrc c cc ccc ccc}
\toprule
$M_A$ & $\tan\beta$ & $\Gamma/M$ & $\hat\kappa$ & \multicolumn{2}{c}{lobes[\%]} & \multicolumn{3}{c}{$\delta$[\%] for $\sigma_m/m\!=\!8,10,15\%$} & \multicolumn{3}{c}{mass shift[\%]}\\
\midrule
450 & 22 & 0.9\% & $-12.7-0.3i$ & $+6.0$ & $-6.6$ & $-0.6\pm4.1$ & $+0.1\pm4.3$ & $+1.9\pm4.5$ & $-0.8$ & $-1.0$ & $-1.4$\\
600 & 34.7 & 2.2\% & $-10.9+0.4i$ & $+9.4$ & $-11.3$ & $+1.7\pm4.6$ & $+4.3\pm4.9$ & $+9.7\pm6.1$ & $-0.9$ & $-1.2$ & $-2.2$\\
750 & 33.4 & 2.0\% & $-11.0-0.3i$ & $+11.4$ & $-7.7$ & $+5.6\pm5.6$ & $+6.8\pm5.8$ & $+10.3\pm6.4$ & $-0.9$ & $-1.1$ & $-1.7$\\
820 & 50 & 4.5\% & $-10.6-0.2i$ & $+9.4$ & $-9.3$ & $+3.3\pm2.3$ & $+4.3\pm2.4$ & $+7.3\pm2.8$ & $-0.9$ & $-1.1$ & $-1.6$\\
\midrule
600 & 40 & 2.8\% & -- & $+8.7$ & $-9.3$ & $+0.8\pm1.4$ & $+1.6\pm1.4$ & $+3.4\pm1.5$ & $-0.8$ & $-1.0$ & $-1.3$\\
1000 & 50 & 4.4\% & -- & $+9.5$ & $-8.0$ & $+5.6\pm1.1$ & $+7.7\pm1.3$ & $+12.2\pm1.8$ & $-0.8$ & $-1.1$ & $-1.7$\\
\bottomrule
\end{tabular}
\caption{Results for $b\bar bH/A\to b\bar bb\bar b$. Columns: interference parameter from the fit of Eq.~(\ref{eq:fit}) (errors  $\simeq \pm1$ in the real and imaginary parts); parton-level interference relative to the signal in $[M-2\Gamma,M]$ and $[M,M+2\Gamma]$; change of the fitted signal yield; and shift of the mean reconstructed mass, for three resolutions. {The upper four points lie on the ATLAS boundary; the lower two lie inside the excluded region and were computed with about ten times larger Monte Carlo samples, to reduce the statistical uncertainty on $\delta$. 
} }
\label{tab:bbH}
\vspace*{-2mm}
\end{table}

\begin{figure}[t]
\centering
\includegraphics[width=0.99\textwidth]{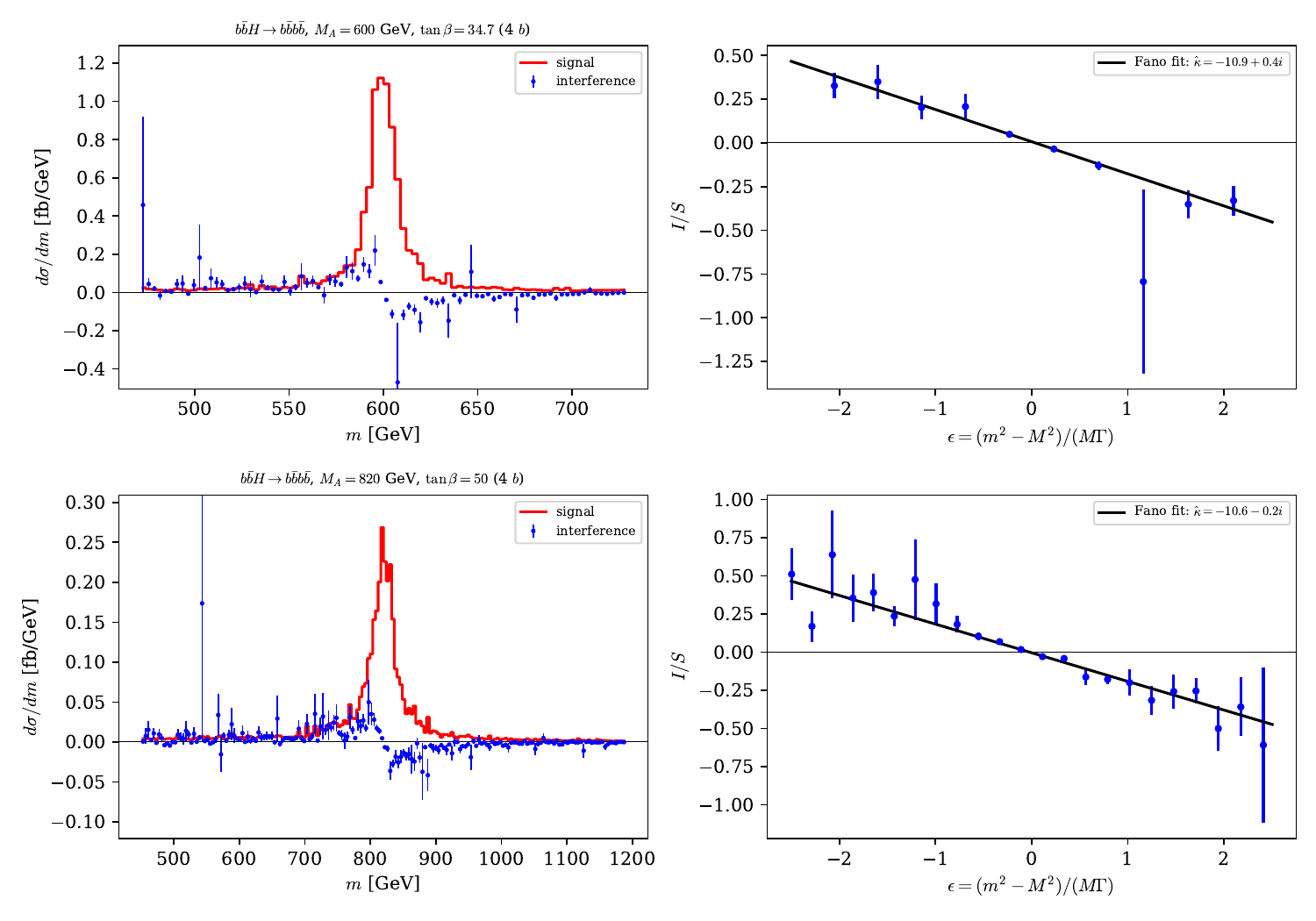}
\vspace*{-3mm}
\caption{Interference effects in $b\bar bH\to b\bar bb\bar b$ at $M_A=600$~GeV for $\tan\beta=34.7$ (top) and $M_A=820$~GeV, $\tan\beta=50$ (bottom). Left: parton-level distributions of the signal (red) and of the interference (blue), as functions of the mass of the two leading $b$ quarks. Right: $I/S$ as a function of $\epsilon$ compared with the linear fit of Eq.~(\ref{eq:fit}).}
\label{fig:bbH}
\vspace*{-3mm}
\end{figure}

\begin{figure}[!h]
\centering
\includegraphics[width=0.99\textwidth]{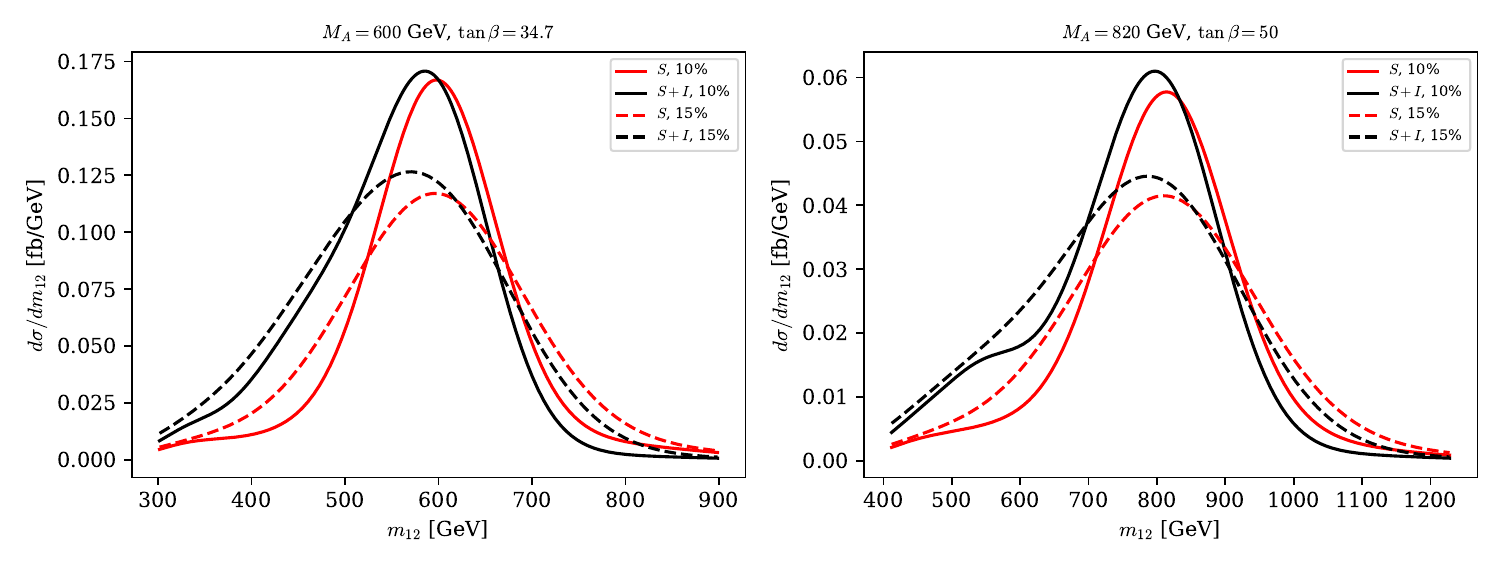}
\vspace*{-3mm}
\caption{Interference effects in $b\bar bH\to b\bar bb\bar b$ for$M_A=600$~GeV and $\tan\beta=34.7$ (left) and $M_A=820$~GeV and $\tan\beta=50$ (right). We display the signal alone and signal plus interference after Gaussian smearing with $10\%$ and $15\%$ resolution.}
\label{fig:bbHsm}
\vspace*{-3mm}
\end{figure}

The results are summarised in Table~\ref{tab:bbH} and Figs.~\ref{fig:bbH}--\ref{fig:delta} and the main outcomes of the analysis can be summarized  as follows. 

For the Fano parameter, at all four boundary points the fit gives $\hat\kappa\simeq-11\pm1$ (between $-10.6$ and $-12.7$), with an imaginary part compatible with zero. The looser selection with at least three $b$ quarks gives consistent values ($-8.5$ to $-11$). The interference is thus almost purely antisymmetric: an excess below the resonance and a deficit above, each about $\pm(6$--$11)\%$ of the signal within $2\Gamma$ of the peak, consistent with $1/|\hat\kappa|$.

As for the fitted signal yield, because $\Im\,\hat\kappa\simeq0$, the change of the yield comes from the slope term of Eq.~(\ref{eq:delta}), which is positive since $\Re\,\hat\kappa<0$ and $p<0$. It grows with the resolution and with $\Gamma/M$: $\delta\approx0$ to $+7\%$ for $10\%$ resolution and up to about $+10\%$ for $15\%$. The higher-statistics points confirm this trend, with $+1.6\pm1.4\%$ at $(600,40)$ and $+7.7\pm1.3\%$ at $(1000,50)$.

For the Higgs mass shift, the antisymmetric distortion shifts the apparent resonance mass downward by about $1\%$ for a $10\%$ resolution, and by up to $2\%$ for $15\%$ (Fig.~\ref{fig:bbHsm}). This shift is robust, being the same at all points within errors.

Varying the reference scale between $H_T/4$ and $H_T$ changes the absolute signal by $\pm38\%$ but $\hat\kappa$ by only $\pm9\%$ (from $-9.9$ to $-11.9$ at $M_A=600$~GeV) and $\delta$ by less than $\pm0.2\%$ in absolute terms. This confirms that higher-order corrections largely cancel in these ratios. For the looser three-$b$ selection the signal rate is about five times larger and $\hat\kappa$ is consistent, but the Monte Carlo uncertainty on $\delta$ is too large ($\pm7$--$12\%$) for a firm statement.

Finally, for the impact on the ATLAS exclusion boundaries,  since the signal rate scales as $\tan^2\beta$, a change $\delta$ of the effective signal moves a rate-limited contour by $\Delta\tan\beta/\tan\beta\simeq-\delta/2$. With $\delta\approx+(0$--$7)\%$ for a $10\%$ resolution, the boundary moves toward smaller $\tan\beta$ by up to about one unit at $M_A=600$--$820$~GeV, and by about two units at $M_A=1$~TeV, $\tan\beta\!=\!50$. These shifts are within the uncertainties of our calculation and small compared with the systematic uncertainties of an analysis with $S/B$ of a few per cent. The region excluded by this channel is in any case also excluded by $H/A\to\tau\tau$, as seen in Fig.~\ref{fig:bench}.


\section{Interference in the $tbH^\pm\to t\bar tb\bar b$ channel}
\label{sec:Hp}

The $H^\pm$ couples to $tb$ through $\overline m_t\cot\beta\,P_L$ and $\overline m_b\tan\beta\,P_R$; the first dominates at low and the second at high $\tan\beta$. Since the top quark is heavy, its helicity is not conserved and there is no helicity suppression. The resonant $t\bar b$ pair is a colour singlet, while in QCD the $t$ and $\bar b$ belong to different quark lines ($g\to t\bar t$ and $g\to b\bar b$), with a colour-singlet projection of order $1/N_c$. As in the $b\bar b$ channel, the residue and the width are both proportional to the square of the dominant coupling, so $\hat\kappa$ is nearly independent of $\tan\beta$.

\begin{table}[!h]
\centering\small\setlength{\tabcolsep}{4pt}
\begin{tabular}{rrr c c ccc ccc}
\toprule
$M_{H^\pm}$ & $\tan\beta$ & $\Gamma/M$ & $\hat\kappa$ & $\sigma_S$[fb] & \multicolumn{3}{c}{$I/S\,$by$\,|m\!-\!M|/\Gamma$[\%]} & \multicolumn{3}{c}{$\delta$[\%] for $\sigma_m/m\!=\!10,15,20\%$}\\
 & & & & & $<2$ & $2$--$5$ & $>5$ & & & \\
\midrule
311 & 34.2 & 1.1\% & $-38.2-3.6i$ & 60 & $-0.6$ & $-1.0$ & $-9.5$ & $\quad -6.7$ & $\; -8.3$ & $-9.3$\\
556 & 40.7 & 2.5\% & $-23.7-3.0i$ & 19 & $-1.0$ & $-1.1$ & $-13.7$ & $\quad -4.8$ & $\; -6.7$ & $-8.4$\\
506 & 1.76 & 1.4\% & $-26.4-2.2i$ & 20 & $-0.5$ & $+0.3$ & $-10.5$ & $\quad -2.4$ & $\; -3.8$ & $-5.1$\\
\bottomrule
\end{tabular}
\caption{Results for $tbH^\pm\to t\bar tb\bar b$. Columns: interference parameter (errors $\pm1$--$2.5$ in the real part and $\pm1$--$2$ in the imaginary part); LO signal cross section after cuts in the mass window; interference relative to the signal in three regions of the reconstructed $tb$ mass; and change in the fitted signal yield (Monte Carlo errors $\pm0.5$--$0.7\%$).}
\label{tab:Hp}
\vspace*{-1mm}
\end{table}

\begin{figure}[!h]
\centering
\includegraphics[width=0.999\textwidth]{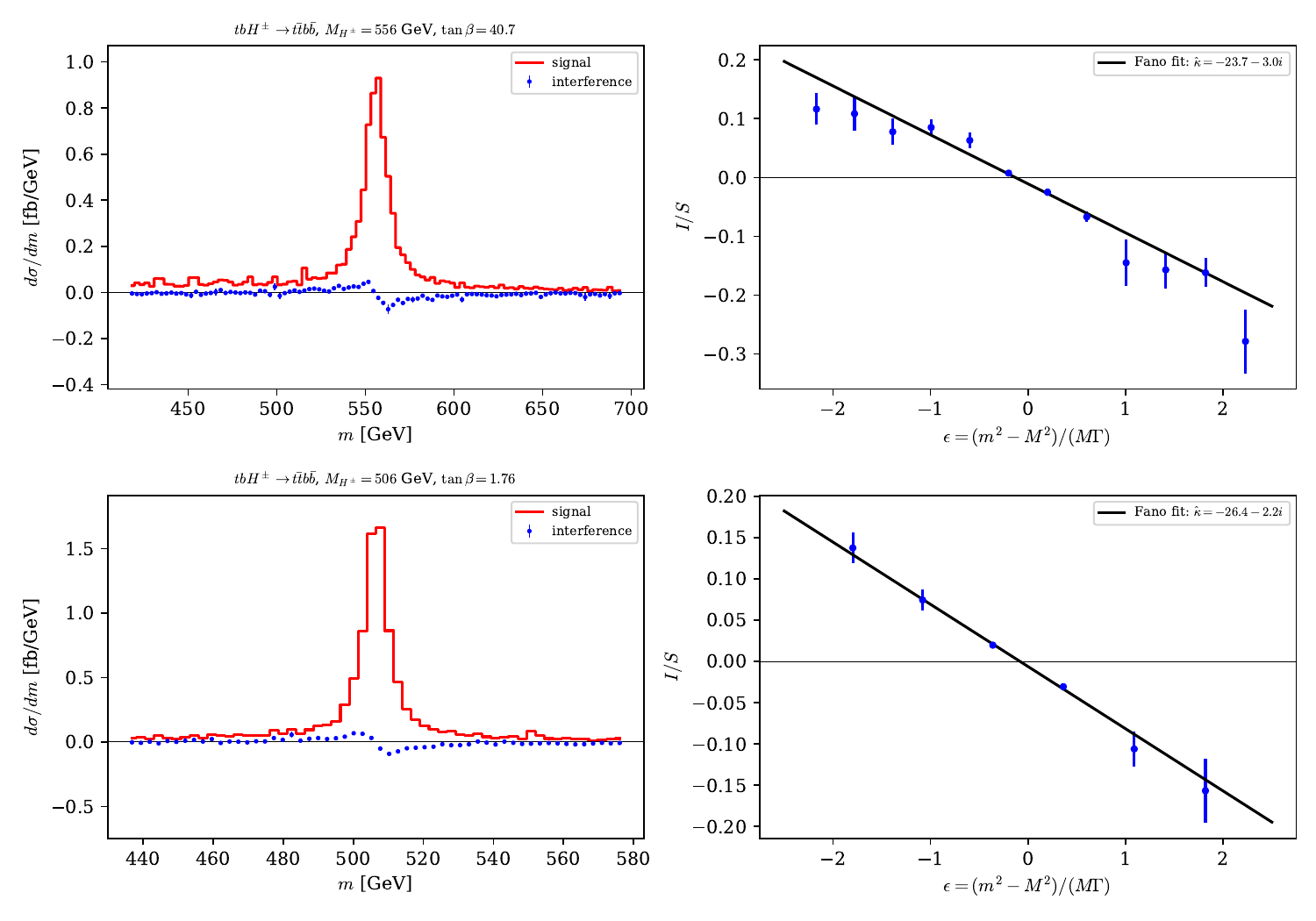}
\vspace*{-3mm}
\caption{Interference effects in $tbH^\pm\to t\bar tb\bar b$ at $M_{H^\pm}=556$~GeV, $\tan\beta=40.7$ (top) and $M_{H^\pm}=506$~GeV, $\tan\beta=1.76$ (bottom). Left: parton-level distributions of the signal and the interference in the reconstructed $tb$ mass. Right: $I/S$ as a function of $\epsilon$ compared with the linear fit of Eq.~(\ref{eq:fit}).}
\label{fig:Hp}
\vspace*{-3mm}
\end{figure}

\begin{figure}[!h]
\centering
\includegraphics[width=0.999\textwidth]{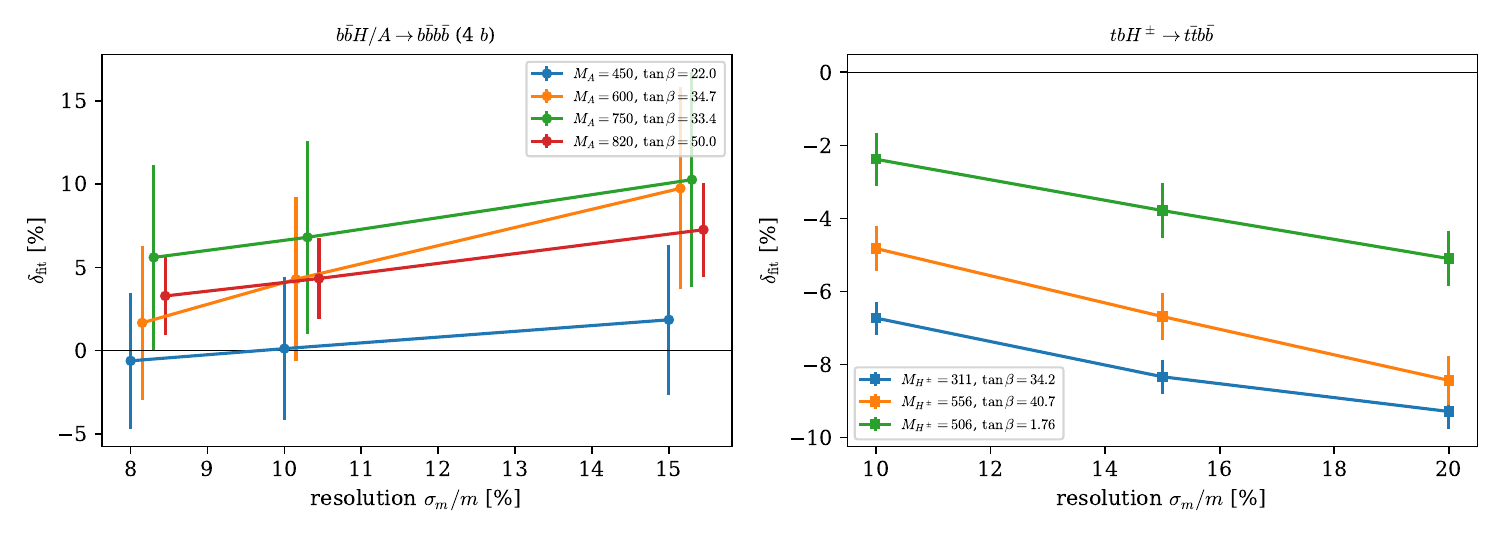}
\vspace*{-3mm}
\caption{Change of the fitted signal yield due to interference as a function of the mass resolution, for the $b\bar bH/A\to b\bar bb\bar b$ (left) and $tbH^\pm\to t\bar tb\bar b$ (right) benchmarks.}
\label{fig:delta}
\vspace*{-3mm}
\end{figure}

The results of this analysis are given in Table~\ref{tab:Hp} and Figs.~\ref{fig:Hp} and~\ref{fig:delta} and can be summarised as follows. 

 First, the resonant interference is small. The fit gives $|\hat\kappa|\simeq24$--$38$, and within $2\Gamma$ of the peak the interference amounts to only $\pm(1$--$3)\%$ of the signal. The phase of $\hat\kappa$ is small and negative, so the symmetric, rate-changing term is $-0.5$ to $-1\%$. The mass shift is negligible, below $0.3\%$.

There is, however, a broad destructive interference, spread over the whole mass window and located mostly more than $5\Gamma$ away from the peak. It amounts to $-(10$--$14)\%$ of the signal. It arises from the off-shell and $t$-channel $H^\pm$ amplitudes and from the reconstruction with the wrong $tb$ pairing, interfering with the large QCD continuum.

For the fitted signal yield, in a narrow-width template fit with fixed background this broad component contributes to $\delta$, which is negative: $-(5$--$9)\%$ at high $\tan\beta$ and $-(2$--$5)\%$ at low $\tan\beta$, increasing with the resolution. In an analysis in which the background normalisation and shape are fitted, part of this broad component would be absorbed into the background, since it amounts to less than $1\%$ of the QCD $t\bar tb\bar b$ rate.

The scale variation changes $\hat\kappa$ by $\pm9\%$ and $\delta$ by $\pm10\%$ of its value.

Finally, as concerns the impact on the exclusion, at high $\tan\beta$ the rate scales as $\tan^2\beta$, so $\delta\approx-7\%$ moves the boundary up by about $3.5\%$, i.e., $\Delta\tan\beta\approx+1.4$ at $\tan\beta\approx35$--$40$; the limit becomes slightly weaker. At low $\tan\beta$ the rate scales as $\cot^2\beta$, and $\delta\approx-4\%$ moves the boundary down by $\Delta\tan\beta\approx-0.03$. Both regions are presently also excluded by other searches: at high $\tan\beta$ by $H/A\to\tau\tau$ and $H^\pm\to\tau\nu$, and at low $\tan\beta$ by $gg\to H/A\to t\bar t$ and the $h$-coupling measurements.

\section{Conclusions}
\label{sec:conx}

We have studied signal--background interference in the searches for the heavy MSSM Higgs bosons at high $\tan\beta$. Using the Fano parameter $\hat\kappa$ as criterion, we have shown that the $\tau\tau$ and $\tau\nu$ channels, which dominate the present exclusion are not affected by interference: the interfering background either has a different initial state or opposite $\tau$ helicities. Only the $b\bar bH/A\to b\bar bb\bar b$ and $tbH^\pm\to t\bar tb\bar b$ channels require a calculation, which we have performed at leading order with exact tree-level matrix elements. We have given reasons not to expect much difference at NLO.

In the {$b\bar bb\bar b$} channel, the interference is not width-suppressed, contrary to the SM process $gg\to hh\to b\bar bb\bar b$. It proceeds through QCD diagrams in which the resonant $b$ and $\bar b$ belong to different quark lines, and it gives $\hat\kappa\simeq-11$, almost independently of $M_A$, $\tan\beta$ and the $\Delta_b$ corrections. The result is a peak--dip distortion of about $\pm10\%$ of the signal, a downward shift of the apparent mass by about $1\%$, and a change of the fitted signal of $0$ to $+10\%$, depending on the mass resolution and $\Gamma/M$.

In the {$t\bar tb\bar b$} channel, the resonant interference is small, since $|\hat\kappa|\simeq25$--$40$, but a broad non-resonant destructive interference reduces the fitted signal by $2.5$--$10\%$ for a fixed background.

The corresponding shifts of the exclusion contours are of order one to two units in $\tan\beta$, toward stronger limits for $b\bar b$ and weaker limits for $tb$, in regions that are currently also excluded by the $\tau\tau$ and $\tau\nu$ searches.

These effects are small compared with the systematic uncertainties of the present analyses, which have $S/B$ of a few per cent. However, we expect the statistical and systematic uncertainties to be reduced significantly when future data sets are analysed. The LHC has already accumulated $\simeq 500$~fb$^{-1}$ and the HL-LHC is expected to provide $\simeq 3000$~fb$^{-1}$. Moreover, the mass shift in the $b\bar b$ channel and the broad interference in the $tb$ channel should be taken into account when the searches become precise enough to measure the mass of a signal.

Our results rely on several simplifications: we use leading-order matrix elements (but we vary the reference scale, and the ratios are stable); we use the four-flavour scheme; we consider parton-level final states without showering, hadronisation, top decays or $b$-tagging; we assume Gaussian resolutions and a template fit with fixed background; our benchmark points on boundaries extracted from the published figures. A full treatment would be needed in experimental analyses for a quantitative reinterpretation of the limits. Nevertheless, our simplified analysis has identified the main expected effects of interference effects at high $\tan \beta$ that should be taken into account in future experimental analyses.

\paragraph{Acknowledgements.} 
We thank Claude Anthropic for valuable technical help. A.D. is supported by the Spanish grant PID2024-161668NB-I00 and thanks  CERN for hospitality.

\end{document}